\documentclass[conference]{IEEEtran}
\IEEEoverridecommandlockouts

\usepackage{cite}
\usepackage{amsmath,amssymb,amsfonts}
\usepackage{algorithmic}
\usepackage{graphicx}
\usepackage{textcomp}
\usepackage{xcolor}
\def\BibTeX{{\rm B\kern-.05em{\sc i\kern-.025em b}\kern-.08em
    T\kern-.1667em\lower.7ex\hbox{E}\kern-.125emX}}

\usepackage{algorithm}
\usepackage{array}
\usepackage[caption=false,font=normalsize,labelfont=sf,textfont=sf]{subfig}
\usepackage{stfloats}
\usepackage{url}
\usepackage{verbatim}
\usepackage{mathrsfs}
\usepackage{booktabs}
\usepackage{cuted}
    
\begin{document}

\title{OSDM: Chirp-Based Multicarrier Waveform for MI-based Wireless Underground Communications}

\author{Guozheng Zhao, Guanghua Liu~\IEEEmembership{Senior Member,~IEEE}, Yi Liu
\thanks{This work was supported in part by the National Key Research and Development Program of China under Grant 2024YFB2908802, Hubei Key Research and Development Program under Grant 2025BCB120, and Natural Science Foundation of Wuhan under Grant 2025040601020215. \textit{(Corresponding author: Guanghua Liu.)}}
\thanks{Guozheng Zhao, Guanghua Liu and Yi Liu are with the School of Cyber Science and Engineering, Huazhong University of Science and Technology, Wuhan 430074, China (e-mail: guozheng\_zhao@hust.edu.cn; guanghualiu@hust.edu.cn; yiliu6868@hust.edu.cn).}}

\maketitle

\begin{abstract}
Wireless underground magnetic induction communications suffer from severe path loss, low received signal-to-noise ratio (SNR), and resonance-constrained non-flat channel responses. Existing full-load multicarrier waveforms prioritize spectral utilization but lack controllable dimensional redundancy for reliable low-SNR transmission. Moreover, directly sparsifying OFDM, OCDM, or AFDM does not adapt their physical-frequency structures to band-edge attenuation and localized spectral notches. In this paper, we propose Orthogonal Scalable-Chirp Division Multiplexing (OSDM), which introduces structured sparsity into an expanded signal space to enable a configurable tradeoff between processing gain and transmission rate. A chirp-weighted DFT and its inverse are developed to construct a digitally realizable orthogonal chirp basis. In addition, the chirp scale and structured seed-frequency span are adaptively configured to reshape the dominant physical-frequency energy distribution, thereby balancing frequency diversity against exposure to weak spectral regions. An MMSE-based frequency-domain equalization scheme is developed, and the corresponding processing gain, post-equalization SINR, BER, and effective throughput (Goodput) are analyzed. Numerical results show that OSDM achieves lower BER and higher Goodput than conventional OFDM and OCDM at low SNR. Furthermore, under increasingly non-flat underground channels, adaptive OSDM consistently outperforms OFDM, OCDM, and AFDM, where the improvement originates from enhanced waveform-channel matching rather than additional processing gain.
\end{abstract}

\begin{IEEEkeywords}
Orthogonal Scalable-Chirp Division Multiplexing (OSDM), wireless underground communication, magnetic induction, multicarrier waveform design, processing gain.
\end{IEEEkeywords}

\section{Introduction}
Wireless underground communication (WUC) plays an important role in applications such as underground environmental and infrastructure monitoring, precision agriculture, and mine safety \cite{ranjan2018deepsense, zhang2023loraaid, shaikh2022recent, lin2020experimental}. Among WUC techniques, magnetic-induction-based WUC (MI-WUC) is particularly attractive for lossy underground media because it relies on low-frequency magnetic coupling between coil antennas \cite{chavda2026multi, lin2015distributed, liu2024frequency}. However, MI-WUC links suffer from are constrained by strong coupling attenuation, low received signal-to-noise ratio (SNR), and resonance-constrained non-flat channel responses\cite{chai2025magnetic, liu2024conductor, chen2023novel}. Therefore, transmission design for MI-WUC should improve data rate while ensuring transmission distance.

In existing WUC systems, researchers have focused more on waveforms that ensure link survivability, even at the expense of spectral efficiency \cite{zhao2026magnetic, ZHAO2023100776, 11207648, jia2022two}. For example, Long Range (LoRa), based on chirp spread spectrum (CSS) modulation, has been introduced in underground communications to acquire higher receiver sensitivity and extended communication ranges \cite{9685610}. This is mainly because CSS spreads a small amount of information over wider time-frequency resources and then concentrates the signal energy through coherent demodulation, thereby providing strong robustness under low-SNR conditions \cite{aldhaheri2024lora}. However, the low data rate is insufficient to meet the growing communication demands of emerging applications in extreme environments, such as large-scale data backhaul, real-time status monitoring, and multimedia sensing \cite{pham2020radio}. 

This limitation naturally motivates the exploration of orthogonal multicarrier chirp waveforms, which aim to improve the data rate by transmitting multiple chirp components simultaneously while preserving the low-SNR transmission capability of CSS modulation in LoRa. Along this direction, existing studies seem to provide related waveform designs, such as orthogonal chirp-division multiplexing (OCDM) and affine frequency division multiplexing (AFDM) \cite{omar2020spectrum, 10087310}. However, these waveforms are still built upon full-load orthogonal multiplexing, where all available dimensions are occupied for information delivery, leaving no explicit reserve redundant dimensions for controllable energy concentration or processing gain under low-SNR conditions \cite{omar2021performance, li2025affine}.

Some existing work on sparse OCDM or AFDM appears to meet this requirement \cite{tao2025affine, liu2024orthogonal, tao2024affine, zhu2023design}. For example, the authors in \cite{jia2024ocdm} developed an OCDM system with index modulation (OCDM-IM) for autonomous underwater vehicle communications to improve transmission efficiency through sparse subchirp activation. However, this sparsity is mainly used to carry additional index bits for multiplexing-gain enhancement rather than to preserve structured redundancy for processing-gain realization. Their results further show that, in the low-SNR regime, OCDM-IM can even exhibit worse BER than conventional OCDM due to active-index detection errors. 

In addition, even though sparsity is utilised to provide processing gains, sparse OFDM, AFDM and OCDM schemes still face challenges in MI-WUC. MI-WUC links are subject to resonant antennas and narrowband matching networks, and variations in soil electromagnetic properties and antenna loading may cause bandwidth contraction, center-frequency detuning, band-edge attenuation, localized spectral notches, and frequency-dependent phase distortion. Under such a resonance-constrained non-flat channel, OFDM confines each information symbol to a localized physical-frequency component. If the assigned subcarrier falls within a deeply attenuated region, the symbol suffers a substantial SINR loss, leading to pronounced BER degradation. By contrast, although OCDM and AFDM (for high-mobility doubly selective channels) spread each information symbol over nearly the entire nominal bandwidth to exploit frequency diversity and mitigate the impact of localized spectral fades, such full-span spreading also forces every information dimension to overlap attenuated band edges and spectral notches. Consequently, the strongly nonuniform frequency-domain weighting after equalization degrades the post-equalization SINR, leading to residual inter-dimensional interference and BER deterioration.

These limitations indicate that sparsing existing multi-carrier chirp modulation techniques is insufficient for reliable transmission over underground MI channels. Although deactivating a subset of signal dimensions can preserve redundancy for low-SNR reception, it does not determine how the remaining dimensions should be structured or how their energy should be distributed over the physical frequency band. Therefore, a waveform designed for underground wireless communications should provide not only controllable signal-space redundancy, but also a channel-adaptive frequency-spreading structure. More specifically, two coupled adaptation dimensions are required. The first is the signal-space expansion degree, which controls the dimensional redundancy available for coherent signal recovery and thereby enables a tradeoff among processing gain, communication range, and transmission rate. The second is the physical-frequency spreading structure, which should be adjusted according to the underground MI channels response to balance frequency-diversity acquisition against exposure to severely attenuated spectral regions. Existing sparse OFDM, OCDM, and AFDM schemes do not jointly provide these two adaptation capabilities.

To address these requirements, this paper proposes Orthogonal Scalable-Chirp Division Multiplexing (OSDM), which introduces structured sparsity into an expanded signal space while retaining orthogonal multicarrier transmission. A chirp-weighted DFT (CW-DFT) and its inverse CW-DFT (ICW-DFT) are developed to construct a digitally realizable orthogonal chirp basis. Different from deactivating several dimensions of an existing transform, OSDM employs a structured mapping matrix to decouple the information dimension from the waveform dimension, thereby preserving controllable dimensional redundancy for low-SNR signal recovery. In addition, OSDM provides a configurable physical-frequency energy distribution by jointly adjusting the chirp scale and seed-frequency span. When the underground MI channels is flat, a broader frequency-spreading structure can be selected to exploit frequency diversity. When pronounced band-edge attenuation or spectral notches occur, the dominant energy footprint can be concentrated within a more favorable frequency region to reduce exposure to weak spectral components. Therefore, OSDM enables a channel-dependent balance between frequency diversity and weak-spectrum exposure, while maintaining the same average transmit energy.

Moreover, we develop a frequency-domain equalization (FDE) scheme for channel dispersion compensation and analytically characterize the processing gain of OSDM over linear time-invariant (LTI) channels. In addition, the performance of OSDM is further investigated under carrier frequency offset (CFO) and the underground MI channels with a non-flat frequency response. Numerical results demonstrate that OSDM achieves lower BER and higher effective throughput (Goodput) than OCDM and OFDM at low SNR, confirming a more favorable tradeoff between processing gain and spectral efficiency for communication-range--rate adaptation. Furthermore, under resonance-constrained non-flat underground MI channels, adaptive OSDM outperforms OFDM, OCDM, and fixed-parameter AFDM, with its advantage increasing as the channel non-flatness becomes more severe. This gain results from adaptively balancing frequency diversity and exposure to weak spectral regions. The main contributions of this paper are summarized as follows:

\begin{itemize}
    \item We propose Orthogonal Scalable-Chirp Division Multiplexing (OSDM) for underground wireless communications. By introducing structured sparsity into an expanded signal space, OSDM enables a configurable tradeoff between processing gain and transmission rate. Moreover, it adjusts the chirp scale and structured seed-frequency span to improve waveform-channel matching over resonance-constrained non-flat channels, thereby improving the communication performance. Among these, the CW-DFT and ICW-DFT are developed to support its digital realization.

    \item We analyze the processing gain of the proposed OSDM scheme under LTI channels. Furthermore, we give an FDE scheme to compensate for channel dispersion in OSDM and characterize its processing gain over LTI channels. In addition, we theoretically analyze the robustness and the effective throughput (Goodput) of the proposed OSDM system under underground environments, including multipath fading, CFO and the underground MI channels with a non-flat frequency response.
    
    \item We conduct the performance analysis to validate the effectiveness of the proposed OSDM system in underground environments. Specifically, we first evaluate the BER gain driven by processing gain under low-SNR conditions. Moreover, we verify the effectiveness of the proposed OSDM system using linear equalization over frequency-selective channels. Finally, we demonstrate the tradeoff between processing gain and data rate and evaluate the performance of OSDM over underground MI channels with a non-flat frequency response, comparing with OFDM, OCDM, and AFDM (for high-mobility doubly selective channels).   
\end{itemize}

\section{Chirp-Weighted DFT}
In this section, we develop the chirp-weighted DFT (CW-DFT) and its inverse to provide a digitally realizable orthogonal chirp basis for the proposed OSDM system. For communication in extreme environments, the waveform should not only preserve orthogonality but also support structured sparsity to achieve dimensionality reduction, thereby ensuring processing gains at low SNR conditions. 

There are some works employing chirp-based orthogonal bases to construct multicarrier systems. For example, orthogonal chirp division multiplexing (OCDM) adopts the discrete Fresnel transform (DFnT) to operate its modulation scheme, which can be viewed as a special case of the affine Fourier transform (AFT) with $c_1=c_2=1/2N$ \cite{10453991}. The discrete affine Fourier transform (DAFT) is also used in the AFDM system. The corresponding AFT can be illustrated as \cite{bemani2021afdm}:
\begin{equation}
S(f) = \begin{cases}
\int_{-\infty}^{+\infty} s(t) \frac{\mathrm{e}^{-j(\frac{a}{2b}f^2+\frac{1}{b}ft+\frac{d}{2b}t^2)}}{\sqrt{2\pi|b|}} \mathrm{d}t, & \quad b \neq 0 \\
s(df) \frac{e^{-j\frac{cd}{2}f^2}}{\sqrt{a}}, & \quad b = 0
\end{cases}
\end{equation}
where the parameters $(a,b,c,d)$ form an invertible matrix $\mathbf{M}=\begin{bmatrix}a&b\\c&d\end{bmatrix}$ with $ad-bc=1$.

Whether it is OCDM based on DFnT or AFDM based on DAFT, their standard constructions are primarily designed for full-load orthogonal multiplexing, rather than explicitly preserving dimensional redundancy. Specifically, in the OCDM system, the number of orthogonal chirp subcarriers is directly linked to the time-bandwidth product of the underlying chirp basis, and its discrete implementation is given by DFnT function of N points. Similarly, traditional AFDM is also constructed as an N-dimensional full-carrier multi-carrier system based on an N-point DAFT. 

However, this does not imply that AFT/DAFT-based constructions are unsuitable for the current problem. Rather, AFT/DAFT provides a general family of linear frequency-domain transformations, and its limitations lie in the traditional DAFT-based AFDM formula, which is primarily tailored for full-load orthogonal multiplexing. Therefore, to overcome these limitations while preserving orthogonality, we redesign the orthogonal basis. This substrate can be viewed as a task-oriented specialization of the AFT/DAFT family, better suited for the structured sparsity objectives of OSDM. Motivated by the time-domain chirping philosophy of CSS/LoRa, we retain only the input-side quadratic phase weighting together with the standard DFT kernel, and the chirp-weighted DFT is:
\begin{equation}
a[k]=\sum_{n=0}^{N-1}x[n]e^{j\pi\alpha n^2}\cdot e^{-j\frac{2\pi nk}{N}}=\mathrm{FFT}\{x[n]e^{j\pi\alpha n^2}\}[k]
\label{CW-DFT}
\end{equation}

The corresponding ICW-DFT can be shown as
\begin{equation}
\begin{aligned}
x[n]&=\frac{1}{N}\sum_{k=0}^{N-1}a[k]e^{-j\pi\alpha n^2}\cdot e^{j\frac{2\pi kn}{N}}
\\&=e^{-j\pi\alpha n^2}\cdot IFFT\{a[k]\}[n]
\end{aligned}
\label{ICW-DFT}
\end{equation}
where $\alpha$ is a variable, which depends on the demand for transmission rate and communication range.

There are some properties of this operator: a) the operator is linear because it consists of the FFT and pointwise phase multiplication, which are linear operations; b) Moreover, multiplying the FFT outputs by a quadratic phase sequence introduces only a pointwise phase rotation. Since the weighting has unit magnitude, the orthogonality of the Fourier basis is preserved, ensuring that subcarriers constructed with this operator remain mutually orthogonal; c) the operator involves FFT and phase multiplication, resulting in an overall complexity of $O(NlogN)$, which is comparable to conventional FFT. d) this operation is a unitary operator, since FFT is a unitary transform and the phase factor belongs to complex exponential functions with a constant modulus of 1. Notice that while the CW-DFT is a unitary transform preserving orthogonality and energy, the proposed OSDM system is non-unitary due to sparse subcarrier loading and signal-space expansion.

\section{Proposed OSDM System Model}

In this section, we introduce the process of constructing the OSDM system based on chirp-weighted DFT. The digital implementation of the OSDM system is also presented, which includes modulation and demodulation.

According to the discussion on the orthogonality of linear sweep-frequency signals in the OCDM system \cite{10214498}, if the initial frequency intervals of chirp signals with a fixed slope, $\alpha=N/T^2$, are equal and differ by multiples of $1/T$,  these chirp signals are pairwise orthogonal. For the OCDM system with bandwidth $B$, $N=BT$ represents the time-bandwidth product of the fundamental chirp basis function. In this context of full-band loading, $N$ corresponds identically to the total number of orthogonal subcarriers. 

In this study, we consider a system bandwidth $B$ with a symmetric frequency range of $(-B/2, B/2)$. However, we distinguish the bandwidth of each individual subcarrier, denoted as $b$. By defining the bandwidth expansion factor $m$ such that $B=mb$, the fundamental relationship for the orthogonal basis is generalized as $N=bT$.

The time-frequency relationship of the subcarrier needs to be designed as $f_{k}(t)=\alpha t+\frac{k}{T}$. In order to achieve adjustability of $N$, we refer to LoRa where $N=2^{SF}$, in which the duration of each subcarrier is $T=2^{SF}/b$. Moreover, the number of subcarriers is set to $M$, which is even. Considering the limited overall bandwidth, the time-frequency relationship of the subcarriers can be further expressed as:
\begin{equation}
f_{k}(t)=-\alpha t+\frac{B}{2}-\frac{k}{T}
\end{equation}

The corresponding phase expression is
\begin{equation}
\varphi=e^{-j\pi[\frac{N}{T^2}t^2-(B-\frac{2k}{T})t]}
\label{phase expression_B}
\end{equation}

\begin{figure}[t]
\centering
\includegraphics[width=2in, height=1.8 in]{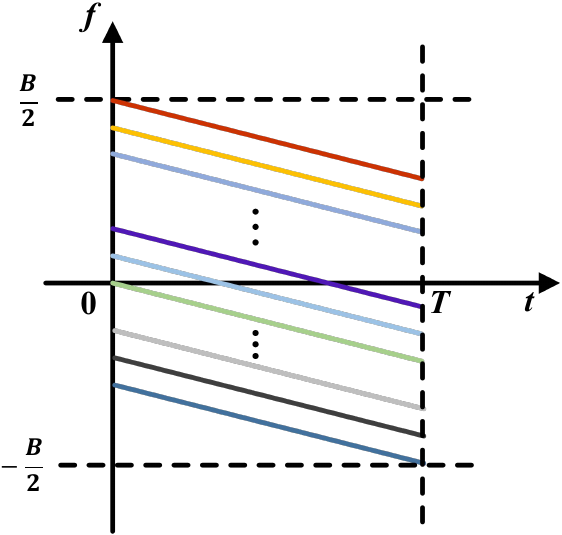}
\centering
\caption{The spectrogram of orthogonal chirps with period $T=N/b$ under the orthogonality condition with $\alpha= N/T^2$ and $\Delta f=1/T$.}
\label{time and frequency}
\end{figure}

Although the above design can meet requirements in the analog domain, to preserve the full processing gain of the subcarriers in the digital domain, it is necessary to ensure that the frequency range of each subcarrier is $b$, which means that the discretization should be performed within the bandwidth, i.e., $\Delta T=1/B=1/mb$. It does not meet the requirement of the classical operator-discrete Fresnel transform (DFnT) for the multicarrier structure of chirp signals $\Delta T=1/b$. Therefore, we use the CW-DFT/ICW-DFT to design the OSDM system, which does not require $\Delta T=1/b$. In contrast, it only requires consistent overall sampling and identical discrete points in the DFT.
If we use Eq. (\ref{phase expression_B}) to construct the subcarrier and discretize it, we can obtain
\begin{equation}
\begin{aligned}
\psi^{^{\prime}}&=\psi(t)\mid_{t=n\frac{T}{N}}=e^{-j\pi[\frac{n^{2}}{m^{2}N}-(B-\frac{2k}{T})\cdot n\frac{T}{mN}]}\\
&=e^{-j\pi\frac{n^{2}}{m^{2}N}}\cdot e^{j\pi(B-\frac{k}{T})\cdot n\frac{T}{mN}}
\end{aligned}
\end{equation}

Compared to Eq. (\ref{CW-DFT}), we can see that there are two issues that lead to differences between the above equation and Eq. (\ref{CW-DFT}): a) The parameter $B$ restricts the complete expression of $k$ and $n$; b) The number of discrete points $mN$ does not match the number of subcarriers $M$.


In order to ensure the orthogonality between subcarriers while maximizing spectral efficiency, we construct a unified chirp subcarrier structure, where the signal is constrained in the symmetric baseband range $(-B/2, B/2)$. It can be shown in Fig.~\ref{time and frequency}. This is achieved by introducing a central frequency offset $b/2$ to the linear chirp model, which aligns the sweep trajectory symmetrically around DC. Consequently, the unified instantaneous frequency for the $k$-th subcarrier is defined as:
\begin{equation}
f(t)=-\frac{N}{T^2}t+\frac{b}{2}+\frac{k}{T},\quad k=-\frac{M}{2},\ldots,\frac{M}{2}-1
\end{equation}



Based on this, the phase expression can be calculated as
\begin{equation}
\psi_{k}(t)=e^{-j\pi(\frac{N}{T^2}t^2-\frac{2k}{T}t-bt)},0\leq t<T
\end{equation}

It can be readily proved that $\int_0^T\psi_k(t)\psi_m^*(t)dt=T\delta[k-m]$, which means the chirp waveforms are mutually orthogonal.

In the OSDM system, PAM, PSK, and QAM can be used for modulation. According to the modulation format, the information bits are encoded by mapping them to symbols from a codebook $\chi$. In this system, the $k-th$ chirp is $x(k)\in\chi$. Thus, the discrete OSDM signal can be calculated as:
\begin{equation}
\begin{aligned}
\mathrm{s}[n]&=s(t)|_{t=n\Delta t}=[\sum_{k=-\frac{M}{2}}^{\frac{M}{2}-1}x(k)\psi_{k}(t)]|_{t=n\Delta t}
\\&=e^{-j\pi\frac{n^{2}}{m^{2}N}}\cdot\sum_{k=-\frac{M}{2}}^{\frac{M}{2}-1}x(k)e^{j\frac{2\pi (k+N/2)n}{mN}}
\end{aligned}
\label{s[n]}
\end{equation}

In Eq. (\ref{s[n]}), we can see that the exponential term includes a frequency index shift, which corresponds to the symmetric baseband allocation. In order to align the logical subcarrier indices with the physical frequency bins and eliminate the residual linear phase, we let $l=k+N/2$ and $\widetilde{x}(l)=x(l-N/2)$. Thus, $s[n]$ can be replaced as:
\begin{equation} 
s[n] = e^{-j\pi\frac{n^{2}}{m^{2}N}}\sum_{l=\frac{N-M}{2}}^{\frac{N+M}{2}-1}\widetilde{x}(l)e^{j\frac{2\pi ln}{mN}} 
\label{eq:final_discrete_s} 
\end{equation}

Furthermore, the number of sampling points $mN$ is not equal to the number of subcarriers $M$. Therefore, we use the zero-padding (ZP) to process the above equation, which can maintain the orthogonal structure while increasing the number of time sampling points to match the DFT length. 

Considering the periodicity of DFT and possible bandwidth expansion ($M\geq N$), the ZP matrix $\mathbf{P}\in\{0,1\}^{mN\times M}$ can be illustrated as $\mathbf{P}=\begin{bmatrix}\mathbf{e}_{u(0)},\mathbf{e}_{u(1)},\ldots,\mathbf{e}_{u(M-1)}\end{bmatrix}$, where $\mathbf{e}_j$ denote the $j$-th standard basis vector of dimension $mN$. Moreover, $u(k)$ determines the physical frequency bin for the $k$-th symbol and is given by the cyclic shift requirement:
\begin{equation}
u(k)=\left(k+\frac{N-M}{2}\right)\mathrm{mod}(mN),\quad k=0,1,\ldots,M-1
\end{equation}


Based on this, the discrete transmit signal vector $\mathbf{s}$ can be given as:
\begin{equation}
\mathbf{s}=\mathbf{D}_{chirp}\mathbf{F}_{mN}^{H}\mathbf{P}\mathbf{x}
\end{equation}
where $\mathbf{D}_{chirp}=diag\left(e^{-j\pi\frac{n^{2}}{m^{2}N}}\right)$, $\mathbf{F}_{mN}^{H}$ denotes the normalized IDFT matrix, and $\mathbf{x}\in\mathbb{C}^{M\times1}$is the transmitted symbol vector, defined as $\mathbf{x}=[x(0),x(1),\ldots,x(M-1)]^T$.

In practical systems with a fixed DFT size $N_{DFT}=mN$, we define the expansion factor as $m = N_{FFT}/N$. Furthermore, the matrix $\mathbf{P}$ is explicitly designed to map the $M$ information symbols to the central frequency indices of the IFFT processor. This allows the system to adaptively switch between high-rate (low $m$) and long-range (high $m$) modes by simply varying $N$ without changing the hardware sampling rate.

At the receiver, the transmitted symbols can be recovered by performing CW-DFT (Eq. (\ref{CW-DFT})). The recovered symbols are:
\begin{equation}
\mathbf{\hat{x}}=\mathbf{P}^{H}\mathbf{F}_{mN}\mathbf{D}_{chirp}^{H}\mathbf{s}
\end{equation}


\section{Processing Gain Analysis}
In this section, we analyze the processing gain (PG) of the proposed OSDM system by defining it as the ratio between the signal-to-noise ratios (SNRs) before and after signal recovery over an LTI channel. We assume that perfect synchronization is achieved and that channel state information is available at the receiver through ideal channel estimation. The channel is modeled as an additive white Gaussian noise (AWGN) channel, and a cyclic prefix (CP) is employed to mitigate inter-symbol interference (ISI). Notice that conventional OFDM, OCDM, and AFDM systems operate under full-band loading with unitary modulation–demodulation over a fixed-dimensional signal space; consequently, the SNR remains invariant before and after demodulation under ideal conditions.

After receiving the signal, the received signal vector $\mathbf{r}$ at the receiver input can be expressed as:
\begin{equation}
\mathbf{r}=\mathbf{Hs}+\mathbf{n}=\mathbf{H}\mathbf{D}_{chirp}\mathbf{F}_{mN}^{H}\mathbf{P}\mathbf{x}+\mathbf{n}
\end{equation}
where $\mathbf{H}$ is the channel impulse response (CIR) matrix, $\mathbf{n}$ is the additive white Gaussian noise vector. Furthermore, each symbol in $\mathbf{x}$ is assumed to be independent and identically distributed (i.i.d) with zero mean and average energy $E_s$.

First, we calculate the SNR before signal recovery. The total energy of the transmitted signal $\mathbf{s}$ is:
\begin{equation}
\begin{aligned}
E_{tx}&=\mathrm{tr}(\mathbb{E}[\mathbf{s}\mathbf{s}^H])=\mathrm{tr}(\mathbf{D}_{chirp}\mathbf{F}_{mN}^H\mathbf{P}\mathbb{E}[\mathbf{x}\mathbf{x}^H]\mathbf{P}^H\mathbf{F}_{mN}\mathbf{D}_{chirp}^H)
\\&=E_s\cdot\mathrm{tr}(\mathbf{P}^H\mathbf{P})=E_s\cdot\mathrm{tr}(\mathbf{I}_M)=ME_s
\end{aligned}
\label{E_tx}
\end{equation}

Let $\gamma=\mathbb{E}[\|\mathbf{Hs}\|^2]/{\mathbb{E}[\|\mathbf{s}\|^2]}$ denote the average channel power gain, the total expected received signal energy is $E_{rx}=\gamma E_{tx}=\gamma ME_s$. Furthermore, the average received power per time-domain sample $P_{in}$ can be calculated by $P_{in}=E_{rx}/{mN}=\gamma ME_s/{mN}$.


The SNR at the input of the despreading module is defined as the ratio of the average signal power per sample to the noise power per sample, $SNR_{in}=P_{in}/{\sigma_n^2}=\gamma ME_s/{mN\sigma_n^2}$

Then, we calculate the SNR after signal recovery. Let $\mathbf{\Phi}^H=\mathbf{P}^H\mathbf{F}_{mN}\mathbf{D}_{chirp}^H$. Assuming the receiver performs equalization to compensate for the channel phase and magnitude distortions, the received signal vector $\mathbf{\hat{x}}$ is:
\begin{equation}
\mathbf{\hat{x}}=\mathbf{\Phi}^H\mathbf{r}=\mathbf{\Phi}^H(\mathbf{Hs}+\mathbf{n})
\end{equation}

The despreading operation coherently accumulates the signal energy dispersed in the time domain. Since the spreading and despreading transforms are unitary, the total received signal energy $E_{rx}$ is preserved and coherently concentrated onto the $M$ information-bearing subcarriers by the matched projection $\mathbf{P}^{H}$, while the remaining $mN-M$ noise-only dimensions are discarded. The average signal power per output subcarrier is: 
\begin{equation}
P_{out}=\frac{E_{rx,total}}{M}=\frac{\gamma ME_s}{M}=\gamma E_s
\end{equation}

Moreover, the noise vector is $\mathbf{\hat{n}} = \mathbf{P}^H \mathbf{F}_{mN} \mathbf{D}_{chirp}^H \mathbf{n}$. Based on this, the covariance matrix of the processed noise is:
\begin{equation}
\begin{aligned}
\mathbf{C}_{\hat{n}}&=\mathbb{E}[\mathbf{\hat{n}}\mathbf{\hat{n}}^H]=\mathbf{P}^H\mathbf{F}_{mN}\mathbf{D}_{chirp}^H\mathbb{E}[\mathbf{n}\mathbf{n}^H]\mathbf{D}_{chirp}\mathbf{F}_{mN}^H\mathbf{P}
\\&=\sigma_n^2\mathbf{P}^H(\mathbf{I}_{mN})\mathbf{P}=\sigma_n^2\mathbf{I}_M
\end{aligned}
\label{C_nosie}
\end{equation}

The SNR at the output per subcarrier is:
\begin{equation}
\mathrm{SNR}_{out}=\frac{P_{out}}{\sigma_n^2}=\frac{\gamma E_s}{\sigma_n^2}
\end{equation}

In summary, the PG can be calculated as:
\begin{equation}
G_p\left(\mathrm{dB}\right)=10\log\left(\frac{\mathrm{SNR}_{out}}{\mathrm{SNR}_{in}}\right)= 10\log\left(\frac{mN}{M}\right)
\end{equation}

\section{Theoretical Performance Analysis}
In this section, we provide a theoretical performance analysis of the proposed OSDM system in extreme environments, including underground and underwater scenarios. Specifically, we first analyze the BER and Goodput of OSDM over frequency-selective multipath fading channels and then extend the analysis to account for carrier frequency offset (CFO). Finally, a quasi-static block-fading model is adopted to evaluate the system reliability under the non-stationary channel conditions commonly encountered in extreme environments.

\subsection{Performance under Multipath Fading and Carrier Frequency Offset}

Consider an $mN$-dimensional OSDM block carrying $M$ independently modulated symbols. To enable a fair comparison with conventional full-load multicarrier systems, the input SNR with respect to the complete signal-space dimension is defined as $\rho={P_{tx}}/{mN\sigma_n^2}$, which represents the average SNR per frequency bin when the transmit power is uniformly distributed over all dimensions. In the OSDM system, the symbol energy is $E_s=P_{tx}/M$ when the number of subcarrier is $M$. Thus, the corresponding symbol-level SNR is $\rho_{\mathrm{OSDM}}={E_s}/{\sigma_n^2}=\rho\cdot({mN}/{M})$.

When the cyclic prefix is sufficiently long such that the channel convolution can be modeled as circular, the discrete-time channel matrix can be diagonalized by the normalized DFT matrix:
\begin{equation}
\mathbf{y}=\mathbf{\Lambda}\mathbf{F}_{mN}\mathbf{s}+\mathbf{w}
\end{equation}
where $\boldsymbol{\Lambda}=\mathrm{diag}(H_{0},\ldots,H_{mN-1})$ represents the channel frequency response and $\mathbf{w}\sim\mathcal{CN}(\mathbf{0},\sigma_n^2\mathbf{I})$. Furthermore, $\Lambda=\sqrt{\gamma}\widetilde{\Lambda}$, in which $\gamma$ is the average channel gain, and $\frac{1}{mN}\sum_{k=0}^{mN-1}|\tilde{H}_k|^2=1$.

At the receiver, a single-tap FDE is applied, followed by inverse DFT and OSDM despreading. The signal can be represented as:
\begin{equation}
\hat{\mathbf{x}}=\mathbf{A}\mathbf{x}+\tilde{\mathbf{w}}
\end{equation}
where $\mathbf{x}\in\mathbb{C}^{M\times1}$ is the transmitted symbol vector, $\mathrm{A}$ is the signal transfer matrix, and $\tilde{\mathbf{w}}$ denotes the noise after equalization and despreading, which is the colored noise.

In order to characterize the system performance under the colored noise, we use the average output SINR as follows:
\begin{equation}
\small
\bar{\gamma}_{\mathrm{out}}=\frac{\mathbb{E}\{\|\mathbf{x}\|^2\}}{\mathbb{E}\{\|\hat{\mathbf{x}}-\mathbf{x}\|^2\}}=\frac{\mathrm{tr}(\mathbf{R}_x)}{\mathrm{tr}((\mathbf{A}-\mathbf{I})\mathbf{R}_x(\mathbf{A}-\mathbf{I})^H)+\mathrm{tr}(\mathbf{C}_{\tilde{w}})}
\end{equation}
where $\mathbf{R}_x=E_s\mathbf{I}_M$ and $\mathbf{C}_{\widetilde{w}}=\mathbb{E}\left[\widetilde{\mathbf{w}}\widetilde{\mathbf{w}}^H\right]$.

To obtain a tractable average characterization, we adopt an isotropic-energy approximation. Specifically, after the chirp-domain unitary rotation and averaging over independent data symbols and random channel realizations, the covariance of the channel-weighted interference is approximated as a scaled identity matrix. Therefore, an M-dimensional orthonormal projection captures, on average, a fraction $M/(mN)$ of its total energy.

For MMSE equalization, the equalizer is given by $\mathbf{G}=\mathbf{\Lambda}^H\left(\mathbf{\Lambda}\mathbf{\Lambda}^H+\rho_{\mathrm{OSDM}}^{-1}\mathbf{I}\right)^{-1}$. Based on the relationship of SINR–MSE used in SC-FDE systems, the SINR can be approximated as:
\begin{equation}
\small
\bar{\gamma}_{\mathrm{MMSE}}^{\mathrm{OSDM}}\approx\left[\left(\frac{1}{mN}\sum_{k=0}^{mN-1}\frac{1}{1+\gamma\rho_{\mathrm{OSDM}}|\tilde{H}_{k}|^{2}}\right)^{-1}-1\right]
\end{equation}

We next extend the preceding SINR framework to characterize the coherent attenuation and inter-dimensional leakage induced by CFO. Let the normalized CFO be denoted by $\varepsilon$. Its time-domain effect can be represented by the diagonal matrix $\boldsymbol{\Gamma}(\varepsilon)=\mathrm{diag}\left(1,e^{j\frac{2\pi\varepsilon}{mN}},\ldots,e^{j\frac{2\pi\varepsilon(mN-1)}{mN}}\right)$. Further, the received signal can be written as $\mathbf{r}=\mathbf{\Gamma}(\varepsilon)\mathbf{H}\mathbf{s}+\mathbf{n}$.

After operating the $mN$-point DFT, it can be given as:
\begin{equation}\mathbf{y}=\mathbf{F}_{mN}\mathbf{r}=\mathbf{\Pi}(\varepsilon)\mathbf{\Lambda}\mathbf{F}_{mN}\mathbf{s}+\mathbf{w}\end{equation}
where $\mathbf{\Pi}(\varepsilon)=\mathbf{F}_{mN}\mathbf{\Gamma}(\varepsilon)\mathbf{F}_{mN}^{H}$ is the ICI matrix. $\mathbf{w}={F}_{mN}\mathbf{n}\sim\mathcal{CN}(0,\sigma_{n}^{2}\mathbf{I}_{mN})$. The entries of $\mathbf{\Pi}(\varepsilon)$ can be expressed as:
\begin{equation}
\begin{aligned}
[\boldsymbol{\Pi}(\varepsilon)]_{k,l}&=\frac{1}{mN}\sum_{n=0}^{mN-1}e^{j\frac{2\pi}{mN}(l-k+\varepsilon)n}
\\&=e^{j\phi_{k,l}(\varepsilon)}\frac{\sin\left(\pi(l-k+\varepsilon)\right)}{mN\sin\left(\frac{\pi}{mN}(l-k+\varepsilon)\right)}
\end{aligned}
\end{equation}

Based on this, the coherent coefficient $c_0(\varepsilon)$ is:
\begin{equation}
c_0(\varepsilon)=[\mathbf{\Pi}(\varepsilon)]_{k,k}=\frac{\sin(\pi\varepsilon)}{mN\sin(\pi\varepsilon/(mN))}
\end{equation}

For the large $mN$, $c_{0}(\varepsilon)\approx\mathrm{sinc}(\varepsilon)$. Furthermore, since $\mathbf{\Pi}(\varepsilon)$ is unitary, each row has unit energy. It means that $\sum_{\ell=0}^{mN-1}\left|[\boldsymbol{\Pi}(\varepsilon)]_{k,\ell}\right|^2=1$ and $\sum_{\ell\neq k}\left|[\boldsymbol{\Pi}(\varepsilon)]_{k,\ell}\right|^2=1-|c_0(\varepsilon)|^2$, which represents the total leakage power induced by CFO. After single-tap equalization and OSDM despreading, the detected signal is:
\begin{equation}
\hat{\mathbf{x}}=\mathbf{P}^{H}\mathbf{F}_{mN}\mathbf{D}_{\mathrm{chirp}}^{H}\mathbf{F}_{mN}^{H}\mathbf{G}\mathbf{y}
\end{equation}
where $\mathbf{G}$ is the single-tap FDE.

In order to obtain a tractable characterization, we separate the CFO coupling matrix into a coherent part and an off-diagonal leakage part $\mathbf{\Pi}(\varepsilon)=c_0(\varepsilon)\mathbf{I}_{mN}+\mathbf{\Pi}_{\mathrm{off}}(\varepsilon)$, where the off-diagonal energy per row $\|\mathbf{\Pi}_{\mathrm{off}}(\varepsilon)\|_{F}^{2}/{mN}=1-|c_{0}(\varepsilon)|^{2}$. After equalization and unitary rotation $\mathbf{U}=\mathbf{F}_{mN}\mathbf{D}_{\mathrm{chirp}}^H\mathbf{F}_{mN}^H$, the CFO-induced leakage term can be written as $\mathbf{U}\mathbf{G}\Pi_{\mathrm{off}}(\varepsilon)\mathbf{\Lambda}\mathbf{U}^{H}\mathbf{P}\mathbf{x}$. Furthermore, the receiver uses $\mathbf{P}^{H}(\cdot)\mathbf{P}$ to the M-dimensional space. We quantify the fraction of leakage power projected onto the M-dimensional space, which can be calculated by:

\begin{equation}
\eta(\varepsilon)=\frac{\mathbb{E}\left[\left\|\mathbf{P}^H\mathbf{U}\mathbf{G}\mathbf{\Pi}_\mathrm{off}(\varepsilon)\mathbf{\Lambda}\mathbf{U}^H\mathbf{P}\mathbf{x}\right\|^2\right]}{\mathbb{E}\left[\left\|\mathbf{U}\mathbf{G}\mathbf{\Pi}_\mathrm{off}(\varepsilon)\mathbf{\Lambda}\mathbf{U}^H\mathbf{P}\mathbf{x}\right\|^2\right]}
\end{equation}

where $0\leq\eta(\varepsilon)\leq1$. Under the energy uniformity approximation, the leakage energy is approximately uniformly distributed over the $mN$ dimensions after the unitary spreading. Thus, the average projected fraction $\eta(\varepsilon)\approx M/mN$.

Therefore, the proportion of the leakage energy is:

\begin{equation}
\small
\frac{\mathbb{E}\left[\left\|\mathbf{P}^H\mathbf{U}\mathbf{G}\mathbf{\Pi}_{\mathrm{off}}(\varepsilon)\mathbf{\Lambda}\mathbf{U}^H\mathbf{P}\mathbf{x}\right\|^2\right]}{\mathbb{E}\left[\left\|\mathbf{P}^H\mathbf{U}\mathbf{G}\mathbf{\Lambda}\mathbf{U}^H\mathbf{P}\mathbf{x}\right\|^2\right]}\approx\left(1-|c_0(\varepsilon)|^2\right)\frac{M}{mN}\end{equation}

Finally, by modeling the leakage energy captured by the detected space as additional uncorrelated self-interference, the output SINR under the CFO can be expressed as:
\begin{equation}
\bar{\gamma}_{\mathrm{out}}^{\mathrm{OSDM}}(\varepsilon)\gtrsim\frac{|c_{0}(\varepsilon)|^{2}\bar{\gamma}_{\mathrm{out}}^{\mathrm{OSDM}}(0)}{1+\frac{M}{mN}\left(1-|c_{0}(\varepsilon)|^{2}\right)\bar{\gamma}_{\mathrm{out}}^{\mathrm{OSDM}}(0)}
\label{CFO-SINR}
\end{equation}
where $\bar{\gamma}_{\mathrm{out}}^{\mathrm{OSDM}}(0)$ is the CFO-free SINR, which can be equal to $\bar{\gamma}_{\mathrm{MMSE}}^{\mathrm{OSDM}}$. This formulation establishes a conservative lower bound, as the true leakage induced by $\Pi_{\mathrm{off}}(\varepsilon)$ remains structured and partially coherent, potentially allowing for further mitigation during the detection process.

For square L-QAM with Gray mapping, the BER can be approximated as:
\begin{equation}
P_b\approx\frac{4}{\log_2L}\left(1-\frac{1}{\sqrt{L}}\right)Q\left(\sqrt{\frac{3\overline{\gamma}_\mathrm{out}^{\mathrm{OSDM}}}{L-1}}\right)
\end{equation}

\subsection{Performance in Extreme Environments with Non-flat Frequency Response}

In underground MI channels with pronounced in-band nonuniformity, the end-to-end frequency response may deviate significantly from its nominal state because of medium-dependent loading, variations in soil electromagnetic parameters, and circuit nonidealities. These effects can jointly cause resonant-bandwidth contraction, center-frequency shift, impedance-matching degradation, and localized spectral notches, resulting in substantial amplitude and phase variations across the occupied band. In this subsection, we analyze the performance of OSDM over this channel and compare it with OFDM, OCDM, and AFDM in simulations where the processing gain is the same.
\subsubsection{Channel Model}
In this part, the equivalent end-to-end response is considered. After separating the large-scale gain from the relative in-band response, the normalized resonance-constrained channel is represented as:
\begin{equation}
H=H_Q(\nu;\beta,\delta)H_\mathrm{d}(\nu)
\end{equation}
where $H_Q(\nu;\beta,\delta)$ is the dominant resonant response and $H_\mathrm{d}(\nu)$ is the normalized residual dispersive response after extracting the dominant resonant envelope. Let $f_r$ denote the actual resonant frequency of the equivalent loaded resonant front end, and $Q_L$ denote its loaded quality factor. A normalized single-resonance transfer function can be expressed as:
\begin{equation}
H_Q(f)=\frac{1}{1+jQ_\mathrm{L}\left(\frac{f}{f_r}-\frac{f_r}{f}\right)}
\end{equation}

When considering bandwidth mismatch and resonance center offset, $H_Q$ can be illustrated as:
\begin{equation}
H_Q(\nu;\beta,\delta)=\frac{1}{1+j2(\nu-\delta)/\beta}
\end{equation}
where $|f-f_r|\ll f_r$, $\nu=(f-f_{0})/B$ is a normalized physical-frequency offset, $\beta={B_{Q}}/{B_{0}}$ denotes the ratio between the resonant bandwidth and the nominal waveform bandwidth, $B_Q\simeq{f_r}/{Q_\mathrm{L}}$ is the approximate loaded 3 dB resonant bandwidth, and $\delta={(f_r-f_0)}/{B}$ denotes the normalized displacement of the actual resonant center relative to $f_0$.

\begin{figure*}[!b]
\vspace{-0.5em}
\noindent\rule{\textwidth}{0.4pt}
\vspace{-1.0em}

\begin{equation*}
\gamma_{S,i}(m)
=
\frac{
\rho_{0}
\left|
\sum_{k=0}^{D-1}
\left|v_{k,i}^{S}(m)\right|^{2}
G_{k}H_{k}
\right|^{2}
}{
\rho_{0}
\sum_{\substack{r=0\\r\neq i}}^{M-1}
\left|
\sum_{k=0}^{D-1}
\left[v_{k,i}^{S}(m)\right]^{*}
G_{k}H_{k}v_{k,r}^{S}(m)
\right|^{2}
+
\sum_{k=0}^{D-1}
\left|v_{k,i}^{S}(m)\right|^{2}
\left|G_{k}\right|^{2}
}
\tag{\ref{eq:post_sinr}}.
\end{equation*}

\vspace{-1.0em}
\end{figure*}

After extracting the dominant resonant envelope, the remaining end-to-end in-band response is modeled by an equivalent finite-tap response. Measurement-based underground-channel studies have used impulse-response models to characterize multiple propagation components, delay dispersion, and coherence-bandwidth behavior \cite{salam2020statistical}.
\begin{equation}
\widetilde{H}_{\mathrm{d}}(\nu)=\sum_{\ell=0}^{L_{h}-1}a_\ell e^{j\phi_l}e^{-j2\pi\nu d_{\ell}}
\end{equation}
where $L_h$ is the number of effective residual components, $a_{\ell}\geq0$ is the magnitude of the component, and $\phi_{\ell}\in[-\pi,\pi)$ is its phase. $d_\ell=B\tau_\ell^\mathrm{eq}$, and $\tau_\ell^\mathrm{eq}$ denotes the equivalent residual delay after the dominant resonant response has been extracted, which can represent propagation dispersion, structural reflections, and residual front-end memory not captured by the first-order resonant model. To separate frequency-flat gain from the residual in-band response shape, $H_{\mathrm{d}}(\nu)$ can be expressed as:
\begin{equation}
H_\mathrm{d}(\nu)=\frac{\widetilde{H}_\mathrm{d}(\nu)}{\sqrt{\frac{1}{D}\sum_{r=0}^{D-1}\left|\widetilde{H}_\mathrm{d}(\nu_r)\right|^2}}
\end{equation}
where $r$ is a dummy physical-frequency-bin index, $D=BT$.

The diagonal frequency-domain channel matrix is:
\begin{equation}
\boldsymbol{\Lambda}_{H}=\mathrm{diag}\left\{H_{0},H_{1},\ldots,H_{D-1}\right\}\in\mathbb{C}^{D\times D}
\end{equation}
where $H_k=H_Q(\nu_k;\beta,\delta)H_\mathrm{d}(\nu_k)$ is the normalized end-to-end channel coefficient at the k-th physical-frequency bin.

Let $G_{LS}$ denote the frequency-flat large-scale power gain, including propagation loss, approximately frequency-independent antenna efficiency, and other large-scale losses. Define the reference SNR as $\rho_0=\frac{E_sG_{\mathrm{LS}}}{N_0}$, where $E_s$ denotes the energy allocated to one information symbol and $N_0$ denotes the noise variance per complex baseband dimension.
\subsubsection{Performance of proposed OSDM}

After cyclic-prefix removal and a D-point DFT, the normalized received vector can be given as:
\begin{equation}
\mathbf{y}_{\mathrm{S}}(m)=\sqrt{\rho_0}\mathbf{\Lambda}_{H}\mathbf{V}_{\mathrm{S}}(m)\mathbf{x}+\mathbf{n}
\end{equation}
where $\mathbf{V}_{\mathrm{S}}(m)=\mathbf{F}_{D}\mathbf{D}_{m}\mathbf{F}_{D}^{H}\mathbf{P}_{m}\in\mathbb{C}^{D\times M}$, $\mathbf{y}_{\mathrm{S}}(m)\in\mathbb{C}^{D}$ denotes the received physical-frequency vector and $\mathbf{n}\sim\mathcal{CN}\left(\mathbf{0}_{D},\mathbf{I}_{D}\right)$ is circularly symmetric complex Gaussian noise.

Under an MMSE equalizer, the despread symbol estimate can be written as:
\begin{equation}
\widehat{\mathbf{x}}_{\mathrm{S}}(m)
=\frac{1}{\sqrt{\rho_0}}\mathbf{V}_{\mathrm{S}}^{H}(m)\mathbf{G}\mathbf{y}_{\mathrm{S}}(m)
=\mathbf{A}_{\mathrm{S}}(m)\mathbf{x}+\widetilde{\mathbf{n}}_{\mathrm{S}}(m)
\end{equation}
where ${\widehat{\mathbf{x}}}_{\mathrm{S}}(m)$ denotes the estimated information-symbol vector, $\mathbf{A}_{\mathrm{S}}(m)=\mathbf{V}_{\mathrm{S}}^{H}(m)\mathbf{G}\mathbf{\Lambda}_{H}\mathbf{V}_{\mathrm{S}}(m)$ is the post-equalization equivalent channel matrix, and $\widetilde{\mathbf{n}}_{\mathrm{S}}(m)=\frac{1}{\sqrt{\rho_0}}\mathbf{V}_{\mathrm{S}}^{H}(m)\mathbf{Gn}$ is the post-equalization noise vector.

Define the MMSE-regularized channel coefficient as:
\begin{equation}
\lambda_k\triangleq G_kH_k=\frac{\rho_0|H_Q(\nu_k;\beta,\delta)|^2|H_\mathrm{d}(\nu_k)|^2}{1+\rho_0|H_Q(\nu_k;\beta,\delta)|^2|H_\mathrm{d}(\nu_k)|^2}
\end{equation}
where $\lambda_{k}\in[0,1)$ denotes the effective channel coefficient after MMSE regularization.
Define the equalizer-noise coefficient as:
\begin{equation}
\chi_k\triangleq|G_k|^2=\frac{\rho_0^2|H_Q(\nu_k;\beta,\delta)|^2|H_\mathrm{d}(\nu_k)|^2}{\left[1+\rho_0|H_Q(\nu_k;\beta,\delta)|^2|H_\mathrm{d}(\nu_k)|^2\right]^2}
\end{equation}
where $\chi_{k}\geq0$ characterizes the noise weighting introduced by the MMSE equalizer.

The useful equivalent-channel coefficient of information stream $i$ is:
\begin{equation}
[\mathbf{A}_{\mathrm{S}}(m)]_{i,i}=\sum_{k=0}^{D-1}\left|[\mathbf{V}_{\mathrm{S}}(m)]_{k,i}\right|^{2}\lambda_{k}
\end{equation}

The residual interference coefficient from information stream $r$ to stream $i$, where $r\neq i$, is:
\begin{equation}
[\mathbf{A}_{\mathrm{S}}(m)]_{i,r}=\sum_{k=0}^{D-1}[\mathbf{V}_{\mathrm{S}}(m)]_{k,i}^{*}\lambda_{k}[\mathbf{V}_{\mathrm{S}}(m)]_{k,r}
\end{equation}

The equalized noise coefficient associated with stream $i$ is:
\begin{equation}
\xi_{\mathrm{S},i}(m)=\sum_{k=0}^{D-1}\left|[\mathbf{V}_{\mathrm{S}}(m)]_{k,i}\right|^{2}\chi_{k}
\end{equation}

\refstepcounter{equation}
\label{eq:post_sinr}
The post-equalization SINR of stream $i$ is therefore expressed by Eq. \eqref{eq:post_sinr}.

For coherent Gray-mapped QPSK with unit average symbol energy, the conditional BER of OSDM mode $m$ is:
\begin{equation}
P_{b,\mathrm{S}}(\mathbf{H};m)=\frac{1}{M}\sum_{i=0}^{M-1}Q\left[\sqrt{\gamma_{\mathrm{S},i}(m)}
\right]
\end{equation}
where the residual linear inter-dimensional interference is treated as an equivalent complex Gaussian disturbance. This approximation is accurate when the residual interference consists of multiple independently modulated symbol contributions.

For a random channel ensemble, the average BER of mode $m$ is:
\begin{equation}
\overline{P}_{b,\mathrm{S}}(m)=\mathbb{E}_{\mathrm{H}}\left[P_{b,\mathrm{S}}(\mathbf{H};m)\right]
\end{equation}

To adapt OSDM to variations in the resonance-constrained underground MI channels, this work employs a CSI-assisted mode-selection strategy. Let M denote the finite set of candidate OSDM modes. At each channel-update instant, the receiver estimates the frequency-domain channel as $\widehat{\mathbf{H}}=[\widehat{H}_{0},\widehat{H}_{1},\ldots,\widehat{H}_{D-1}]^{\mathrm{T}}$. For each $m$, the predicted BER, denoted by 
$\widehat{P}_{b,\mathrm{S}}(m)$, is obtained by substituting the estimated channel coefficients. The transmission mode is then selected as 
\begin{equation}
\widehat{m}=\arg\min_{m\in\mathcal{M}}\widehat{P}_{b,\mathrm{S}}(m)
\end{equation}

Its BER is directly obtained from the preceding fixed-mode expression by setting $m=\widehat{m}$:
\begin{equation}
{P_{b,\mathrm{S}}^{\mathrm{adp}}(\mathbf{H},\widehat{\mathbf{H}})=P_{b,\mathrm{S}}(\mathbf{H};\widehat{m})}
\end{equation}

\section{Numerical Results}

In this section, we evaluate the effectiveness and robustness of the proposed OSDM system in underground communication environments. First, the processing gain of OSDM is verified through BER performance under different modulation orders and sparsity ratios. Then, the performance of adaptive OSDM is evaluated over resonance-constrained non-flat underground MI channels, where OFDM, OCDM, and AFDM are used as baseline schemes. In addition, the rate-reliability tradeoff enabled by adaptive sparsity is demonstrated by comparing the Goodput performance under different sparsity ratios and modulation orders. Finally, the robustness of OSDM against carrier frequency offset (CFO) is investigated to show its ability to maintain reliable transmission under synchronization impairments.


\subsection{Processing Gain Analysis}
\begin{figure}[t]
\centering
\includegraphics[width=2.8in, height=2 in]{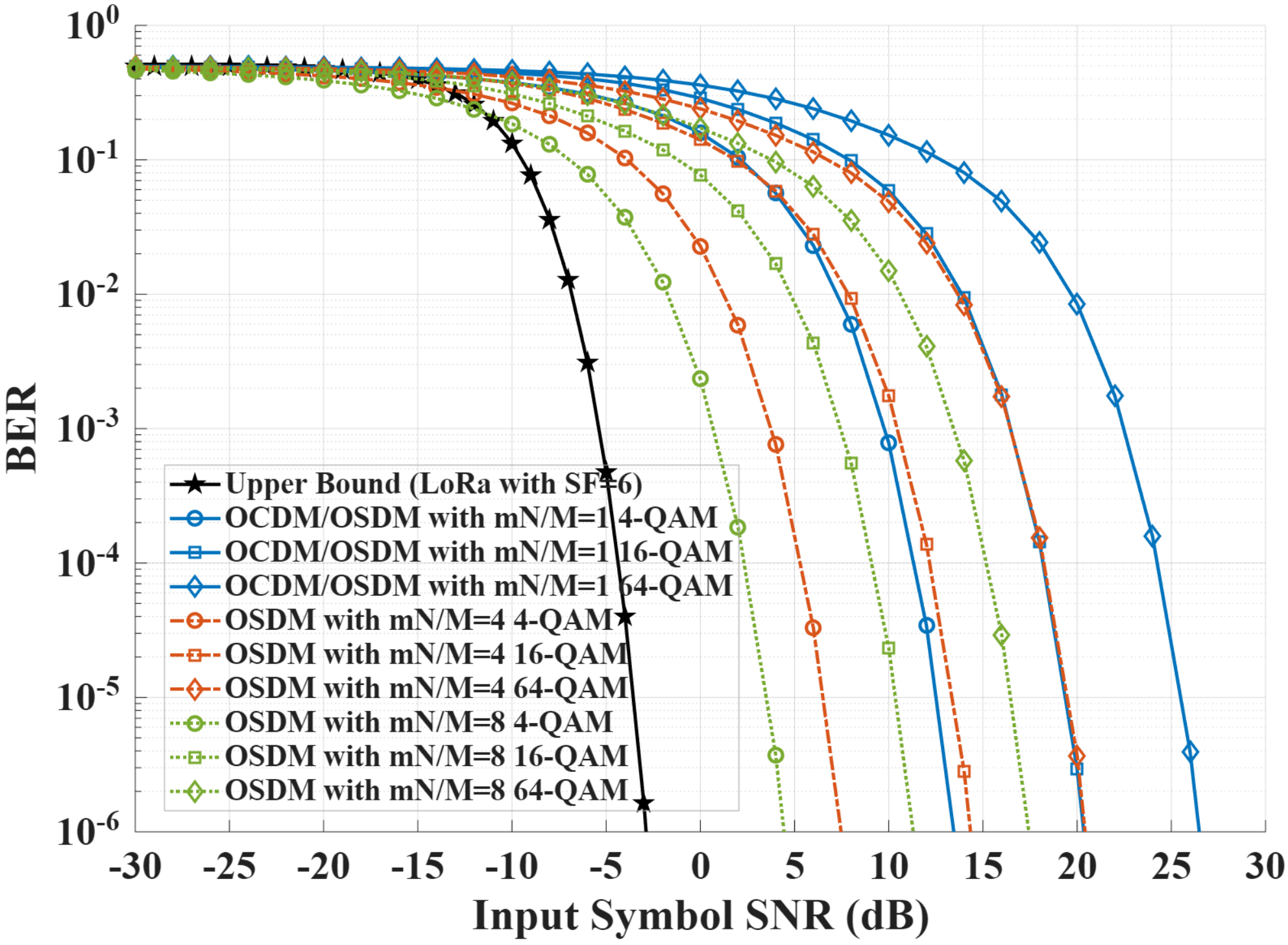}
\centering
\caption{BER performance of OCDM and OSDM system with $mN/M$=4,8,16 using QAM modulation.}
\label{PG}
\end{figure}

In this subsection, the processing gain of the proposed OSDM system is verified based on its BER performance under different modulation orders (4/16/64-QAM) and sparsity ratios ($mN/M$=4, 8), which is shown in Fig. \ref{PG}. When the BER is less than $10^{-3}$, we can see that the BERs of the OSDM system with $mN/M$=4 and $mN/M=8$ exhibit leftward shifts of approximately 6 dB and 9 dB, respectively, relative to the OCDM system (the full-load case), which means processing gains of $10\log4$ dB and $10\log8$ dB, respectively. This exhibits an approximate parallel shift in the QAM order employed. It indicates that the OSDM system focuses signal energy from the expanded dimension onto the effective dimension through de-expansion, whilst noise does not gain equivalent focusing enhancement. Consequently, processing gain is achieved, and link survivability is enhanced under low input SNR conditions. While this reliability enhancement is achieved at the cost of a reduced number of active subcarriers, the resulting reliability–rate trade-off is the effective design choice for extreme environments, which can be discussed in the later subsection.

\subsection{Performance Analysis under Underground Environments with Non-flat Frequency Response}

\begin{figure}[t]
\centering
\includegraphics[width=3.2 in, height=2 in]{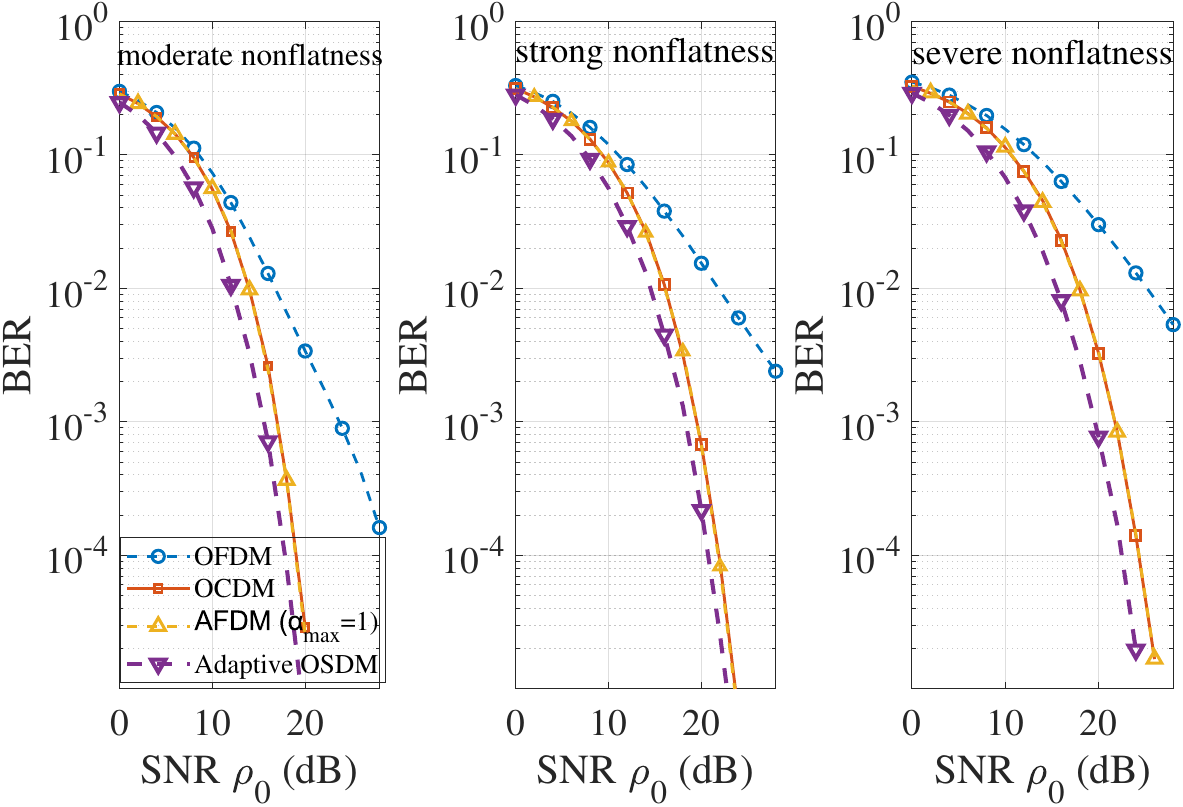}
\centering
\caption{BER performances of OFDM, OCDM, adaptive OSDM, and AFDM ($\alpha_{max}=1$) under the underground MI channels with moderate, strong, and severe non-flat frequency response, where OSDM does not introduce additional processing gain.}
\label{nonflat}
\end{figure}

Fig.~\ref{nonflat} compares the BER performance of OFDM, OCDM, AFDM, and adaptive OSDM under underground environments with non-flat frequency response , where $\beta=1$ and $\delta=0$. Moderate, strong, and severe in-band non-flatness are generated by progressively increasing the delay spread, spectral-notch depth, spectral tilt, and band-edge attenuation. The main parameters are $D=BT=256$, $M=16$, $f_0=2$~MHz, $B_0=20$~kHz, and $N_{\mathrm{CP}}=32$. QPSK modulation, perfect CSI, and MMSE frequency-domain equalization are adopted. Adaptive OSDM selects $m$ from $\mathcal{M}=\{1,2,4,8,16\}$, while AFDM uses $c_1=3/(2D)$. All schemes employ the same bandwidth, symbol energy, and block configuration, without introducing additional processing gain.

As shown in Fig.~\ref{nonflat}, the BER of all schemes deteriorates as the channel becomes increasingly non-flat. OFDM is most sensitive to localized spectral notches because each information symbol is mapped to a limited physical-frequency region. OCDM and AFDM spread each information symbol over nearly the entire nominal bandwidth, which provides frequency diversity but also exposes all information dimensions to attenuated band edges and spectral notches. Such nonuniform channel weighting increases MMSE noise enhancement and residual inter-dimensional interference. In contrast, adaptive OSDM adjusts both the chirp scale and the structured seed span, thereby reducing energy exposure to weak frequency regions while retaining sufficient frequency spreading. At a BER of approximately $10^{-2}$, adaptive OSDM provides about $4$~dB, $7$~dB, and $9$~dB SNR gains over OFDM under the moderate, strong, and severe non-flatness profiles, respectively. It also achieves an approximately $2-3$ dB gain over the OCDM and AFDM schemes in the medium-to-high-SNR region. These results confirm that its performance gain arises from adaptively balancing frequency diversity and weak-spectrum exposure.

\subsection{Rate-Reliability Tradeoff Analysis}
\begin{figure}[t]
\centering
\includegraphics[width=2.8 in, height=1.8 in]{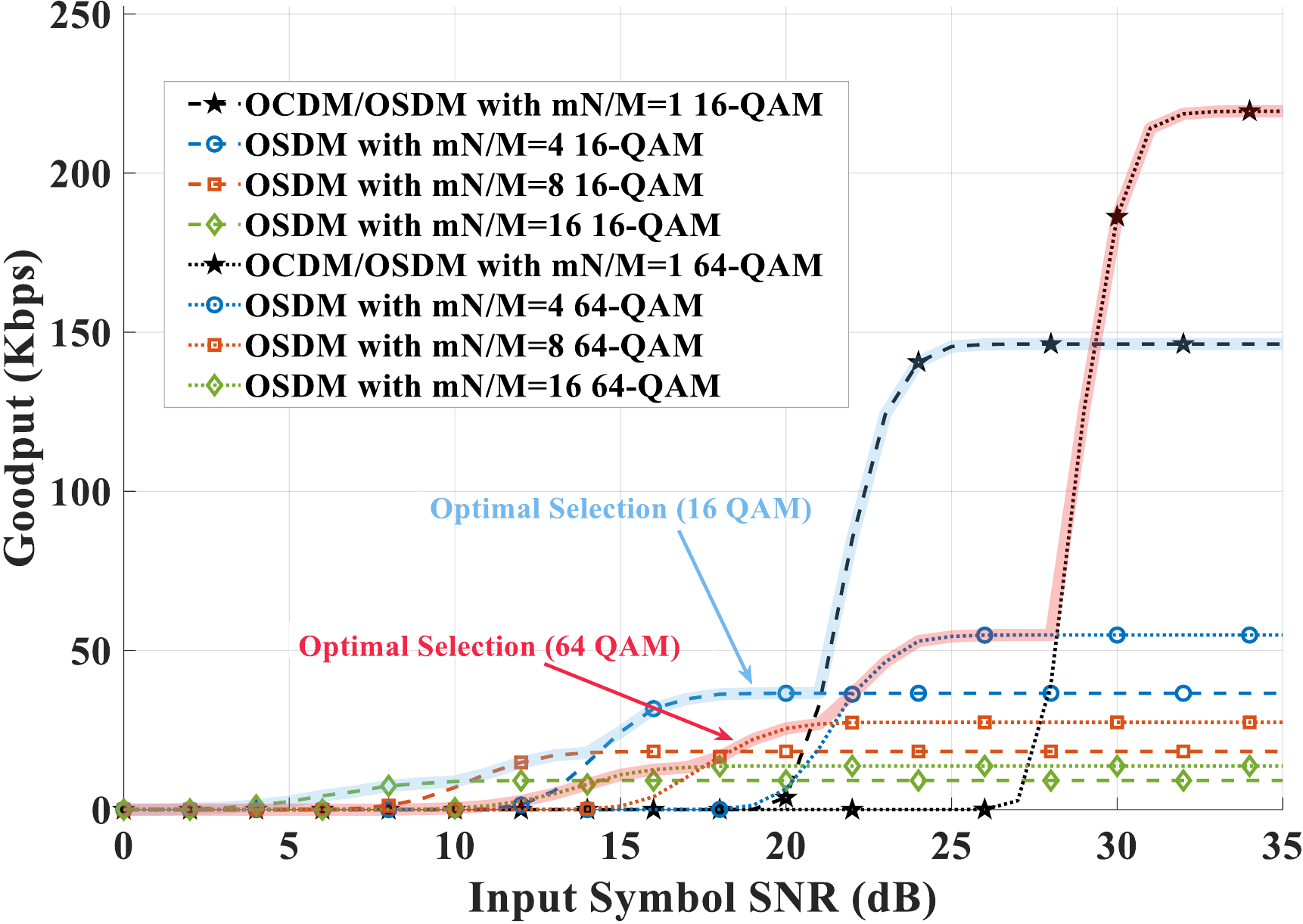}
\centering
\caption{Goodput performance of the OSDM system with $mN/M=4,8,16$ using 16-QAM and 64-QAM.}
\label{tradeoff}
\end{figure}

In this part, the adaptive parameter configuration mechanism for different transmission requirements is verified. Fig. \ref{tradeoff} illustrates Goodput performance of the proposed OSDM system under various sparsity ratios $mN/M$ and compares it with the full-load OCDM system using 16-QAM and 64-QAM.

The results show that, for both 16-QAM and 64-QAM, the sparsity ratio $mN/M$ that maximizes Goodput varies with the input SNR. For the Goodput evaluation, the sampling rate is set to $f_s=40$ kHz, and Goodput is calculated as the number of successfully delivered information bits per block divided by the corresponding block duration. At low input SNRs, link survivability is the dominant limitation, and a larger $mN/M$ improves the block success probability by providing higher PG. As the input SNR increases, the optimal $mN/M$ gradually decreases because BER is no longer the primary bottleneck and higher payload efficiency becomes more important. This confirms that adaptive sparsity enables OSDM to balance processing gain and transmission rate across different SNR regimes. In particular, the 16-QAM OSDM system achieves an effective Goodput of approximately 10 kbps at an input SNR of 10 dB, whereas the 16-QAM OCDM system requires approximately 21 dB to support effective transmission. Moreover, 16-QAM OSDM outperforms 64-QAM OSDM at low SNRs because its larger decision margin, together with the processing gain of OSDM, provides a higher probability of successful detection under noise and multipath distortion.

\subsection{Performance Analysis under Carrier Frequency Offset}
\begin{figure}[t]
\centering
\includegraphics[width=2.8 in, height=1.8 in]{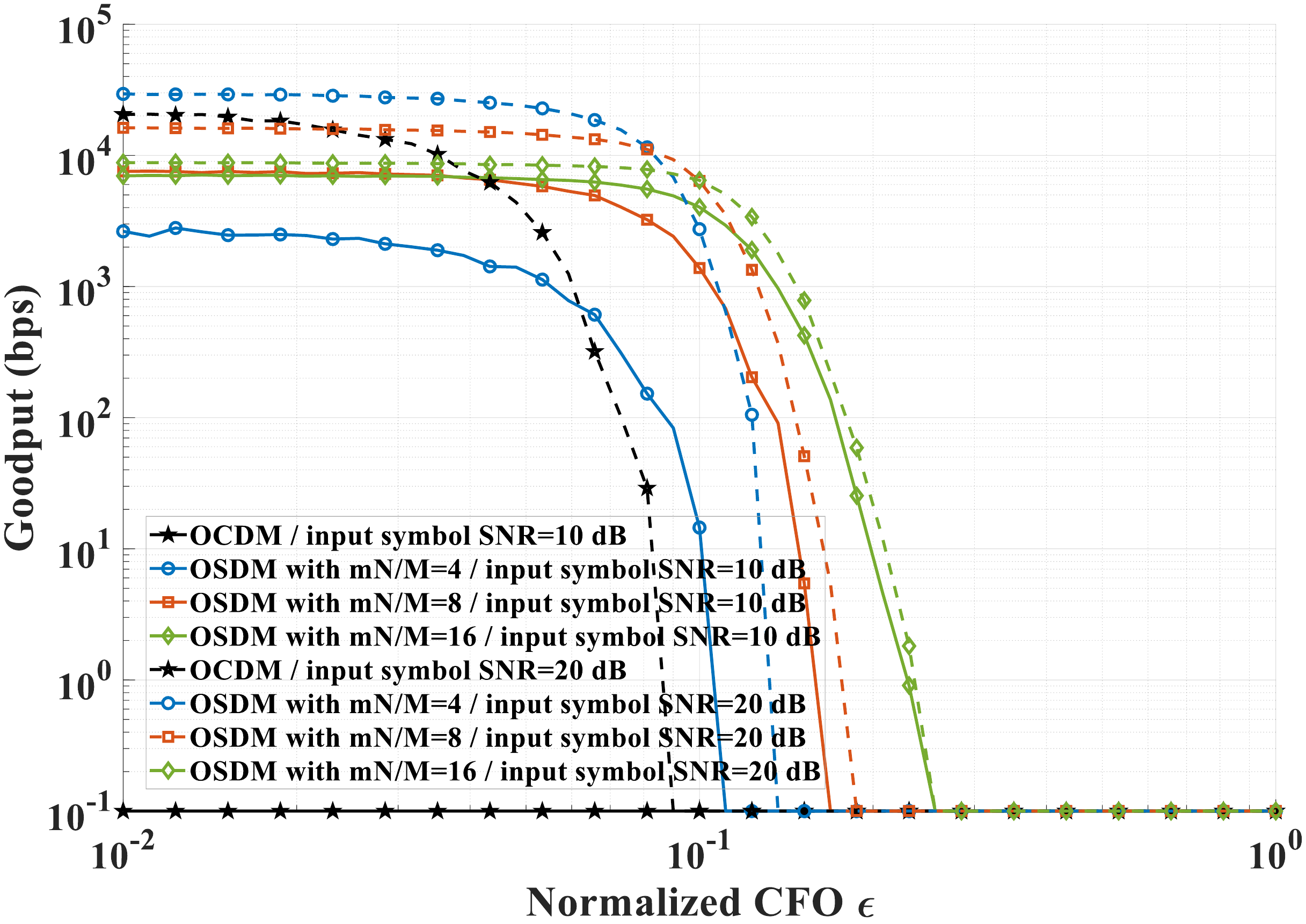}
\centering
\caption{Goodput performance of OSDM system with $mN/M=4,8,16$ under CFO at input SNRs of 10 and 20 dB.}
\label{CFO}
\end{figure}

To evaluate the robustness of the proposed OSDM system under non-synchronous environments, the impact of the CFO on Goodput is analyzed. The discrete block dimension $mN=256$, and the default modulation order is 16-QAM. Fig. \ref{CFO} shows Goodput performance of the proposed OSDM and the OCDM system versus the CFO $\epsilon$ under the input SNRs of 10 and 20 dB. At an input SNR of 10 dB, the OCDM system exhibits near-zero Goodput across the entire CFO range due to the extremely high BER caused by low SNR and multipath fading. In contrast, the OSDM system with $mN/M=16$ can achieve approximately the Goodput of $10$ kbps while tolerating the CFO $\epsilon$ of 0.1. It demonstrates that the processing gain of the proposed OSDM system ensures link survivability under low-SNR conditions, while its sparse structure further enhances tolerance to CFO.

When the input SNR is 20 dB, the link is no longer primarily limited by input SNR. Although the OCDM system shows higher Goodput under near-perfect synchronization, it exhibits a more rapid decline in Goodput performance as the CFO $\epsilon$ increases. For instance, at a normalized CFO of $\epsilon = 0.04$, the OCDM system fails to sustain a Goodput of 10 kbps, whereas the proposed OSDM system maintains this level of performance even when the CFO increases to $\epsilon = 0.1$. In addition, the collapse points of the OSDM system shift toward larger CFO values as the sparsity ratio $mN/M$ increases, indicating that larger sparsity provides stronger CFO robustness. This is primarily because the sparse waveform yields a processing gain that offsets noise, while its increased subcarrier spacing suppresses the interference caused by frequency shifts.

\section{Conclusion}
This paper proposed Orthogonal Scalable-Chirp Division Multiplexing (OSDM) for MI-based WUC. By introducing structured sparsity into an expanded signal space, OSDM provides controllable dimensional redundancy and enables a flexible tradeoff between processing gain and transmission rate. Moreover, by adapting the chirp scale and seed-frequency span, OSDM improves waveform-channel matching over resonance-constrained non-flat channels by balancing frequency diversity against exposure to weak spectral regions. Numerical results show that OSDM requires approximately $9$~dB lower SNR than OCDM to achieve a BER of $10^{-3}$ over the AWGN channel and achieves about $10$~kbps Goodput at an input SNR of $10$~dB, whereas OCDM requires approximately $21$~dB for effective transmission. In addition, under otherwise identical transmission conditions, adaptive OSDM also outperforms OFDM, OCDM, and AFDM (for high-mobility doubly selective channels) over non-flat underground channels. At a BER of $10^{-2}$, it requires approximately $4$~dB, $7$~dB, and $9$~dB lower SNR than OFDM under moderate, strong, and severe channel nonflatness, respectively.  It also achieves an approximately $2-3$ dB gain over the OCDM and AFDM schemes in the medium-to-high-SNR region.

\bibliographystyle{IEEEtran}
\bibliography{ref}

\end{document}